\documentclass[11pt,a4paper]{article}
\usepackage[margin=28mm,top=26mm,bottom=28mm,footskip=14mm]{geometry}
\usepackage{amsmath,amssymb,amsthm,mathtools,booktabs}
\usepackage[authoryear,round]{natbib}
\usepackage{xcolor}
\definecolor{ink}{HTML}{1E4058}
\usepackage[unicode,colorlinks,linkcolor=ink,citecolor=ink,urlcolor=ink]{hyperref}
\hypersetup{
  pdftitle={Priority Fees and Hedge Design in Cross-Venue Arbitrage between Centralized and Decentralized Exchanges},
  pdfauthor={Artem E. Shevchenko and Yury A. Yanovich},
  pdfsubject={Author preprint},
  pdfkeywords={Cross-venue arbitrage, decentralized finance, execution delay, priority fees, hedging, stochastic control}}
\newtheorem{proposition}{Proposition}
\begin{document}
\noindent{\small\sffamily\color{ink}PREPRINT\hfill \href{https://doi.org/10.2139/ssrn.7286862}{Earlier version: SSRN 7286862}}\par
\vspace{3pt}\hrule height .55pt
\begin{center}
\vspace{5pt}
{\LARGE\bfseries Priority Fees and Hedge Design in Cross-Venue\\[3pt]
Arbitrage between Centralized and\\[3pt]
Decentralized Exchanges\par}
\vspace{13pt}
{\large\href{https://orcid.org/0009-0004-0633-1238}{Artem E. Shevchenko}\textsuperscript{1}
\hspace{1.8em}\href{https://orcid.org/0000-0003-4651-7585}{Yury A. Yanovich}\textsuperscript{2}\par}
\vspace{5pt}
{\small\textsuperscript{1}HSE University, Moscow, Russia\\
\textsuperscript{2}Skolkovo Institute of Science and Technology, Moscow, Russia\par}
\end{center}
\begin{abstract}
Arbitrage between centralized (CEX) and decentralized (DEX) exchanges is often modelled as if both legs were executed simultaneously at quoted prices. In practice, the CEX leg can be filled immediately, while the DEX leg waits for block inclusion. We study this mismatch in a model where the trader chooses a priority fee and a linear CEX hedge after observing an arbitrage signal. The priority fee changes the confirmation-time distribution and the hedge changes the exposure during the wait. A mean--variance benchmark gives closed-form rules for both controls. The hedge is a projection on the CEX instrument. An interior fee equates marginal gas cost with the value of shorter exposure. When prices have zero drift and execution delays are independent of price shocks, a higher fee shortens exposure to residual risk while leaving the optimal hedge ratio unchanged. For a power-law execution intensity, we derive the threshold below which the trader bids the minimum fee. We illustrate the sensitivity of the fee rule to network conditions using Binance and Uniswap prices and eight historical Ethereum base-fee distributions.
\end{abstract}
\noindent{\small\textit{Keywords:} Cross-venue arbitrage, decentralized finance, execution delay, priority fees, hedging, stochastic control.\par}

\section{Introduction}

Arbitrage between centralized exchanges (CEXs) and decentralized exchanges (DEXs) exposes the trader to price movements between the two fills~\citep{hagele2024centralized,vk2026trading,lim2026liquidity,gatev2006pairs,chen2017nonparametric}. We consider a trader who sells on a CEX at a known price and submits a purchase to a DEX. The purchase must wait for block inclusion. During this interval, prices, pool liquidity, and execution costs may change. The same observed spread can therefore lead to different realized profits, depending on the priority fee paid for inclusion and the hedge opened while the transaction is pending. Trading costs and delays can exhaust the initial spread~\citep{muck2025wish, shynkevich2021bitcoin}.

The question is how to jointly choose a priority fee and a hedge when the on-chain leg is delayed. Following the EIP-1559 upgrade, the Ethereum fee mechanism separates the protocol base fee from a user-chosen priority component \citep{eip1559,roughgarden2020eip1559,roughgarden2021fee,liu2022empirical}. A higher priority fee can shorten the wait for block inclusion, but it is paid out of the arbitrage surplus, echoing the classic latency arbitrage trade-off observed in traditional markets~\citep{qu2022latency,bertsimas1998optimal,almgren2001optimal}. Conversely, a CEX hedge reduces the price risk accumulated during the wait, but it leaves basis risk whenever the DEX price and the hedge instrument are imperfectly correlated.

Our analysis begins with a one-cycle mean--variance problem that yields closed-form expressions for both the optimal hedge and the priority fee. At a given fee, the hedge offsets the component of the DEX price change that moves with the hedge instrument. The cost of the remaining exposure determines how much the trader will pay to shorten the wait. We then allow the trader to adjust both decisions while the purchase is pending and formulate the corresponding Hamilton--Jacobi--Bellman (HJB) equation~\citep{fleming2006controlled}.

We take prices and the response of execution times to fees as given. To illustrate how the fee rule varies with network conditions, we hold the price signals fixed and vary the gas inputs. A separate comparison with recorded swap transactions measures the scale of the bids.

\section{Model}

Consider a single arbitrage opportunity at time \(t\). The trader executes the CEX leg at price \(S_t^{C}\), submits the DEX transaction, and simultaneously chooses a priority fee \(g>0\) and a hedge position \(h\) in a CEX instrument \(F\). We assume successful execution after a random delay \(\tau\). Following the literature on delayed execution~\citep{cartea2023optimal}, we model the wait explicitly. Conditional on the information \(\mathcal F_t\) and on the chosen fee, we assume
\begin{equation}
    \tau\sim \mathrm{Exp}(\lambda(g)), \qquad \lambda'(g)>0,
\end{equation}
with \(\tau\) independent of the subsequent price shocks. The DEX price \(S^D\) and the hedge instrument \(F\) follow locally diffusive dynamics:
\begin{equation}
    \frac{dS_u^D}{S_u^D}=\mu_d\,du+\sigma_d\,dW_u^{d},\qquad
    \frac{dF_u}{F_u}=\mu_f\,du+\sigma_f\,dW_u^{f},
\end{equation}
with instantaneous correlation \(\rho_{df}\). In the one-cycle calculation we set both drifts to zero and freeze the dollar volatilities at \(\sigma_d S_t^D\) and \(\sigma_f F_t\). Write \(\Delta Y_\tau=Y_{t+\tau}-Y_t\).

For a given trade size \(q>0\), profit up to an additive constant is
\begin{equation}
    \Pi(g,h)=qS_t^C-qP_{t+\tau}^{D,\mathrm{exec}}
    +h(F_{t+\tau}-F_t)-c_{\mathrm{gas}}(g),
\end{equation}
where the DEX execution price is decomposed into the prevailing mid-price and the slippage cost:
\begin{equation}
    P_{t+\tau}^{D,\mathrm{exec}}=S_{t+\tau}^{D}+c_{\mathrm{slip}}(q,L_{t+\tau}).
\end{equation}
Trading against an automated market maker (AMM) incurs a cost that depends on pool depth, trade size, and the pricing function of the pool~\citep{xu2023sok, urusov2025backtesting,angeris2021uniswap,uniswapv3whitepaper,condie2025configurable,adams2025mevslip,chemaya2024power}. For fixed \(q\), we absorb the cost of an immediate swap into a constant and write \(c_{\mathrm{slip}}\) for the additional per-unit cost associated with waiting. We approximate its total conditional mean by
\begin{equation}
    \mathbb{E}\!\left[q\,c_{\mathrm{slip}}(q,L_{t+\tau})\mid\mathcal{F}_t\right]=\frac{A(q,t)}{\lambda(g)}.
\end{equation}

Here \(A(q,t)\geq 0\) is the cost per unit of expected delay. For the static calculation we replace the random slippage charge in \(\Pi\) by this conditional mean throughout. Only the two price changes then contribute to the variance in the mean--variance objective
\begin{equation}
    J(g,h)=\mathbb{E}[\Pi(g,h)\mid\mathcal{F}_t]
    -\frac{\gamma}{2}\mathrm{Var}(\Pi(g,h)\mid\mathcal{F}_t),
\end{equation}
where \(\gamma>0\) represents the trader's risk aversion.

\section{Closed-form policy}

\begin{proposition}[Hedge rule]
Suppose \(\mathrm{Var}(\Delta F_\tau\mid\mathcal{F}_t)>0\). For fixed \(g\), the mean--variance objective is maximized over \(h\) at
\begin{equation}
    h^\star
    =
    q\,\frac{\mathrm{Cov}(\Delta S_\tau^D,\Delta F_\tau\mid\mathcal{F}_t)}
    {\mathrm{Var}(\Delta F_\tau\mid\mathcal{F}_t)}.
\end{equation}
Under the local diffusion approximation,
\begin{equation}
    h^\star=q\,\rho_{df}\frac{\sigma_dS_t^D}{\sigma_fF_t}.
    \label{eq:hstar}
\end{equation}
\end{proposition}

\begin{proof}
The terms in \(J(g,h)\) that depend on \(h\) are the variance terms in
\(\mathrm{Var}(-q\Delta S_\tau^D+h\Delta F_\tau\mid\mathcal{F}_t)\).
This is a quadratic function of \(h\). The first-order condition gives the projection formula. In the diffusion approximation, both the covariance and the variance are proportional to \(\mathbb{E}[\tau\mid g]\), so this factor cancels.
\end{proof}

A higher fee shortens the exposure to both price processes in the same proportion. It therefore changes the residual variance while leaving the hedge ratio unchanged. Substituting \eqref{eq:hstar}, the minimized variance is
\begin{equation}
    \mathrm{Var}(\Pi(g,h^\star)\mid\mathcal{F}_t)=
    \frac{q^2(S_t^D)^2\sigma_d^2(1-\rho_{df}^2)}{\lambda(g)}.
\end{equation}

Let
\begin{equation}
    B_t=A(q,t)+\frac{\gamma}{2}q^2(S_t^D)^2\sigma_d^2(1-\rho_{df}^2).
\end{equation}
\begin{proposition}[Priority-fee rule]
For \(B_t>0\), let incremental gas costs be linear, \(c_{\mathrm{gas}}(g)=pg\), and let execution intensity be \(\lambda(g)=\kappa g^\beta\), with \(p,\kappa,\beta>0\). The unconstrained optimal fee is
\begin{equation}
    g^\star_{\mathrm{uc}}=
    \left(\frac{\beta B_t}{\kappa p}\right)^{1/(\beta+1)}.
    \label{eq:gstar}
\end{equation}
With bounds \(0<g_{\mathrm{lo}}\leq g\leq g_{\mathrm{hi}}\), the optimum is the projection of \(g^\star_{\mathrm{uc}}\) onto that interval.
\end{proposition}

\begin{proof}
After substituting the minimized variance, choosing \(g\) amounts to solving
\begin{equation}
    \max_{g>0}\left\{-pg-\frac{B_t}{\kappa g^\beta}\right\}.
\end{equation}
The derivative is \(-p+\beta B_t(\kappa^{-1})g^{-(\beta+1)}\). Setting it to zero gives \eqref{eq:gstar}. The second derivative is negative.
\end{proof}

The unconstrained fee increases with the cost of waiting \(B_t\) and decreases with the price \(p\) of a unit of priority. The trader bids the minimum whenever
\[
    B_t\leq \frac{\kappa p}{\beta}g_{\mathrm{lo}}^{\beta+1}.
\]
This condition includes \(B_t=0\). A closer hedge reduces the incentive to pay for speed. Even a perfect hedge leaves that incentive intact if \(A(q,t)\) alone exceeds the threshold.

\section{Dynamic extension}

Suppose the trader can now revise \(g\) and \(h\) continuously until the DEX purchase executes, at no adjustment cost. For a transaction still pending, the first jump of \(N_t\) marks execution and has intensity given by
\begin{equation}
    \mathbb{P}(dN_t=1\mid\mathcal{F}_{t^-})=\lambda(g_t,\zeta_t)\,dt+o(dt),
\end{equation}
where \(\zeta_t\) is a deterministic congestion path. We book the initial sale proceeds at settlement, keeping the sale price \(s_c\) fixed. Until then, \(dX_t=h_t\,dF_t\). At execution the hedge closes and the account receives
\begin{equation}
    G(s_c,s_d,l;q,g)=q(s_c-s_d)-q\,c_{\mathrm{slip}}(q,l)-c_{\mathrm{gas}}(g).
\end{equation}

Let \(y=(s_d,f,l)\) be the current Markov state and \(\mathcal L^h\) the diffusion generator of \((X,y)\). At a deadline \(T\), any pending order is cancelled and the position is closed for a net cash flow \(G_T(y)\). Let \(V(t,x,y)\) be the supremum of expected utility of the settled account over admissible controls. With \(V(T,x,y)=U(x+G_T(y))\), the formal HJB equation is~\citep{fleming2006controlled,oksendal2007applied}
\begin{equation}
    0=V_t+\sup_{(h,g)}
    \left\{
    \mathcal{L}^{h}V+\lambda(g,\zeta)\bigl(U(x+G)-V\bigr)
    \right\}.
    \label{eq:hjb}
\end{equation}
At a differentiable interior optimum in \(g\),
\begin{equation}
    \lambda_g(g^\star,\zeta)\bigl(U(x+G)-V\bigr)
    +\lambda(g^\star,\zeta)U'(x+G)G_g=0.
\end{equation}
A separate scale-invariant example illustrates when one spatial coordinate suffices~\citep{merton1971optimum,pham2009continuous}. Set \(h=0\), take \(u=\log(s_c/S^D)\) to be driftless with constant volatility \(\sigma_u\), and suppose the net settlement amounts are \(x\widetilde G(u;\nu,g)\) and \(x\widetilde G_T(u)\) for fixed relative size \(\nu\). Assume positive settlement wealth and fee bounds independent of \(x\). With constant relative risk aversion, \(U(x)=x^{1-\eta}/(1-\eta)\), \(0<\eta<1\), scaling wealth scales both payoffs proportionally. Hence \(V=U(x)\varphi(t,u)\), with
\begin{equation}
    \varphi_t+\frac{1}{2}\sigma_u^2\varphi_{uu}
    +\sup_g \lambda(g,\zeta)
    \left[(1+\widetilde{G}(u;\nu,g))^{1-\eta}-\varphi\right]=0.
\end{equation}
Here \(\varphi(T,u)=(1+\widetilde G_T(u))^{1-\eta}\). A fixed trade size and dollar gas charges generally break this scaling. Equation~\eqref{eq:gstar} instead follows directly from the one-cycle objective.

\clearpage
\section{Calibration and illustration}

We align 43,812 hourly observations of Binance ETH/USDT and Uniswap v3 ETH/USDC (0.05\% pool) from May 2021 to May 2026, treating both stablecoins at par. We fill gaps in the DEX series forward and then backward, up to three hours in each direction. The annualized volatilities of hourly log returns are 0.740 and 0.754, with a spot return correlation of 0.969. We retain the 10,966 signals for which the absolute price difference exceeds its rolling 24-hour 75th percentile~\citep{gatev2006pairs,chen2017nonparametric}.

To vary network conditions while holding these signals fixed, we use eight historical samples of Ethereum blocks. For each sample, we fit a power law to the fraction of base fees below a candidate gas price, multiplied by 300 nominal block opportunities per hour. This measures how often the bid covers the base fee. We use the resulting curves as scenarios for \(\lambda\), since base fees alone cannot identify how a change in the priority fee affects confirmation time.

For a 10 ETH trade, we apply the functional form of \eqref{eq:gstar} to the total gas price in gwei. We proxy risk by the 24-hour rolling variance of the difference between the two spot returns, scaled by squared trade value. We estimate a slippage proxy from swap size and absolute changes in execution prices. The comparison bid is the 70th percentile of each base-fee sample. We restrict the implied mean delay to 5--3,600 seconds. For 192 signals we interpolate towards the next observation in the minute series. For the remaining 10,774 we simulate the price change over that delay using the estimated DEX volatility and the same Gaussian draws for both rules.

We adjust the gross spread for the DEX price move in the direction of the trade and deduct gas and a size-based slippage charge. Table~\ref{tab:regimes} compares the mean of this simulated cash flow divided by its standard deviation across signals. The calculation isolates fee choice and excludes hedge cash flows. The largest difference is 0.113 in the May 2022 scenario. The highest median base fee, in the December 2021 scenario, produces a smaller difference of 0.060.

Separately, we examine 732,530 Uniswap swaps. We compare the post-swap pool price with the Binance close for the same minute. We retain 182,562 swaps of at least 1 ETH whose direction offsets a price gap of at least 3 basis points. A fixed reference bid of approximately 0.562 gwei covers the recorded gas price for 84,274 of these swaps (46.2\%). The filter uses information unavailable when the transaction was submitted. This fraction describes the distribution of gas prices among selected swaps. Estimating the probability that a different bid would have secured execution requires information on competing transactions and their timing.

\begin{table}[!ht]
\small
\setlength{\abovecaptionskip}{0pt}
\caption{Mean-to-standard-deviation ratios of simulated cash flows per signal}
\label{tab:regimes}
\centering
\vspace{4pt}
\begin{tabular}{lrrrr}
\toprule
Scenario & Median base fee & Fee rule & Fixed bid & Difference \\
\midrule
Moderate May 2022 & 42.6 & 0.183 & 0.070 & 0.113 \\
Terra Jun 2022 & 31.7 & 0.233 & 0.170 & 0.063 \\
Congested Dec 2021 & 72.6 & 0.016 & -0.044 & 0.060 \\
NFT Sep 2021 & 59.8 & 0.089 & 0.035 & 0.054 \\
FTX Nov 2022 & 10.5 & 0.326 & 0.276 & 0.049 \\
Dencun Mar 2024 & 44.1 & 0.163 & 0.121 & 0.043 \\
Bald Aug 2023 & 17.1 & 0.310 & 0.275 & 0.035 \\
Banking Mar 2023 & 21.0 & 0.293 & 0.259 & 0.034 \\
\bottomrule
\end{tabular}
\par\medskip
\begin{minipage}{0.93\linewidth}\footnotesize
\textit{Notes:} Median base fees are in gwei. Differences are computed before rounding. Dates identify the gas inputs. All rows use the same price signals.
\end{minipage}
\end{table}

\clearpage
\section{Conclusion}

In the one-cycle model the hedge removes the component of price risk shared by the two venues. The fee determines how long the trader bears the remaining risk. At an interior solution, the marginal cost of a higher bid equals the reduction in expected slippage and the penalty for residual risk. If both are small, the trader pays the minimum admissible fee.

For the same price signals, the advantage of the fee rule on the simulated cash-flow measure varies across the eight scenarios. The median base fee alone does not explain this variation. The effect of a bid on execution also depends on competition for block space~\citep{daian2020flash,qin2022quantifying}. Future research could extend this framework to model strategic competition for block inclusion, such as maximal extractable value (MEV) auctions \citep{vostrikov2025unpacking, seoev2026origins,seoev2025bidding}, and multi-asset portfolio optimization under execution delays and transaction costs \citep{markowitz1952portfolio,alizadeh2003second,tenkam2022optimization}.

\subsection*{Acknowledgements}
The authors thank the HSE University research and academic environment in which this work was developed.

\subsection*{Funding}
This research did not receive any specific grant from funding agencies in the public, commercial, or not-for-profit sectors.

\subsection*{Declaration of competing interest}
The authors declare that they have no known competing financial interests or personal relationships that could have appeared to influence the work reported in this paper.

\subsection*{Data availability}
The study uses publicly accessible Binance market data, Uniswap v3 on-chain swap data, and Ethereum gas/block observations.

\subsection*{Use of AI-assisted tools}
During the preparation of this manuscript, AI-assisted tools were used to help translate and condense a thesis draft into journal-article format. OpenAI Codex assisted with editing, checking the calculations against the code, and typesetting the preprint. The authors take full responsibility for the content of the manuscript.

\subsection*{Author contributions}
\textbf{Artem E. Shevchenko:} Conceptualization, methodology, software, formal analysis, data curation, validation, visualization, writing -- original draft, writing -- review and editing.
\textbf{Yury A. Yanovich:} Supervision, conceptualization, methodology, writing -- review and editing.

\end{document}